\documentclass[aps,superscriptaddress,nofootinbib,onecolumn,a4paper,11pt]{revtex4-2}
\usepackage{amsfonts,amsmath,amssymb}
\usepackage[english]{babel}
\usepackage{graphicx}
\usepackage{natbib}
\usepackage{bm}
\usepackage{dcolumn}
\usepackage{graphicx}
\usepackage{color}
\usepackage{slashed}
\usepackage[usenames,dvipsnames]{xcolor}
\usepackage{soul}
\usepackage{verbatim}
\usepackage{ulem}
\usepackage{mathtools}

\definecolor{forestgreen}{rgb}{0.13, 0.55, 0.13}
\definecolor{internationalorange}{rgb}{1.0, 0.31, 0.0}

\begin{document}

\title{\Large $\pi^0\to e^+  e^-$ decay in the presence of an external magnetic field}
\author{D.~Gomez~Dumm}
\email{dumm@fisica.unlp.edu.ar}
\affiliation{Instituto de F\'isica La Plata, CONICET $-$ Departamento de F\'isica, Facultad de Ciencias Exactas,
Universidad Nacional de La PLata, C.C. 67, (1900) La Plata, Argentina}
\affiliation{CONICET, Rivadavia 1917, (1033) Buenos Aires, Argentina}
\author{S.~Noguera}
\affiliation{Departamento de F\'isica Te\'orica and IFIC, Centro Mixto Universidad
de Valencia-CSIC, E-46100 Burjassot (Valencia), Spain}
\author{N.N.~Scoccola}
\affiliation{CONICET, Rivadavia 1917, (1033) Buenos Aires, Argentina}
\affiliation{Physics Department, Comisi\'{o}n Nacional de Energ\'{\i}a
At\'{o}mica, Avenida del Libertador 8250, 1429 Buenos Aires,
Argentina}

\begin{abstract}
We analyze the decay of the $\pi^0$ meson into an electron-positron pair
under an external uniform magnetic field $\vec B$, in the context of a
two-flavor Nambu-Jona-Lasinio model. In the presence of the magnetic field,
the process turns out to be dominated by one-photon exchange, owing to the
existence of $\pi^0$-photon mixing. As a consequence, despite a
suppression factor $(m_e/m_{\pi^0})^2$, the width $\Gamma(\pi^0\to e^+e^-)$
is found to be comparable to $\Gamma(\pi^0\to\gamma\gamma)$ for $B\sim
0.15$~GeV$^2/e$, and becomes dominant for higher values of $B$. In addition,
it is seen that the decay $\pi^0\to e^+e^-$ can also be relatively
significant for some range of values of the magnetic field around $B\sim
m_{\pi^0}^2/(10e)$, right below the threshold at which the outgoing fermion
states are forced to lie in their lowest Landau levels.
\end{abstract}


\maketitle

\newpage

\section{Introduction}

The effects of intense magnetic fields on the properties of strongly
interacting matter have attracted considerable attention over the past few
decades~\cite{Kharzeev:2012ph,Andersen:2014xxa,Miransky:2015ava,Adhikari:2024bfa}.
This interest has been largely motivated by the realization that strong
magnetic fields may play an important role in a variety of physical
scenarios, including the evolution of the early
Universe~\cite{Grasso:2000wj,Vachaspati:1991nm}, non-central high-energy
heavy-ion collisions~\cite{Skokov:2009qp,Voronyuk:2011jd}, and compact
astrophysical objects such as
magnetars~\cite{Duncan:1992hi,Kouveliotou:1998ze}. It is well established
that magnetic fields give rise to several remarkable phenomena, including
the enhancement of QCD vacuum condensates, commonly known as magnetic
catalysis~\cite{Gusynin:1995nb}, and the reduction of the critical
temperatures associated with chiral-symmetry restoration and deconfinement
transitions in QCD~\cite{Bali:2011qj}.

Within this context, understanding how the properties of light hadrons are
modified by strong magnetic fields has become a highly relevant research
topic. Among these properties, the study of hadronic decays in external
electromagnetic fields has a long history. Already in the mid-1960s, the
effects of simple electromagnetic field configurations on the leptonic
decays of charged pions were
investigated~\cite{Nikishov:1964zza,Nikishov:1964zz}. A few years later,
the neutron beta decay in the presence of a magnetic field was also
analyzed~\cite{FassioCanuto:1970wk,Matese:1969zz}. In most of these early
studies, however, the influence of the external field on the internal
structure of the decaying hadron was neglected.

Only in recent years has the magnetic-field dependence of hadron properties
been studied systematically from a theoretical perspective. This problem
remains particularly challenging because first-principles calculations
require dealing with QCD in its low-energy, nonperturbative regime.
Consequently, theoretical investigations have relied on a variety of
complementary approaches, including lattice QCD, chiral perturbation theory,
and effective quark models of strong interactions (see
Ref.~\cite{Adhikari:2024bfa} and references therein). Of particular interest
are the effects of intense magnetic fields on decay processes that are
forbidden or strongly suppressed in vacuum due to the existence of some
exact or approximate symmetries. In the presence of an external field, new
Feynman diagrams and additional hadronic form factors, absent in vacuum, may
contribute and significantly alter the corresponding decay rates.

The leptonic decays of charged pions are interesting examples in this
sense. In Ref.~\cite{Bali:2018sey}, the decay $\pi^- \to \mu^-
\bar{\nu}_\mu$ in the presence of a background magnetic field $\vec B$ was
investigated using lattice QCD. The numerical calculations in that work show
that for $eB \simeq 0.45\,\text{GeV}^2$ the decay width becomes enhanced by
approximately a factor of 70. Then, in Ref.~\cite{Coppola:2018ygv} a
model-independent parametrization of the one-pion-to-vacuum matrix elements
of the vector and axial-vector hadronic currents in the presence of a
uniform external magnetic field was derived. It was shown that the
vector-current matrix element is characterized by a single form factor that,
unlike in vacuum, does not vanish. Moreover, the corresponding
axial-vector matrix element involves three independent form factors, only
one of which survives in the vacuum limit and corresponds to the
standard pion decay constant, $f_\pi$.

In Ref.~\cite{Coppola:2019idh}, the effects of a uniform magnetic field on
the decays $\pi^- \to e^- \bar{\nu}_e$ and $\pi^- \to \mu^- \bar{\nu}_\mu$
were studied within the Nambu--Jona-Lasinio (NJL) model. The enhancement
found in lattice QCD for the muonic channel was successfully reproduced. In
vacuum, the electronic decay mode is helicity suppressed relative to the
muonic mode by a factor $m_e^2/m_\mu^2 \sim 10^{-4}$. In the presence of a
magnetic field, however, this suppression affects only one of the four
relevant form factors. The remaining contributions increase with the field
strength, leading to an enhancement of roughly six orders of magnitude in
the decay width $\Gamma(\pi^- \to e^- \bar{\nu}_e)$ at $eB \simeq
1\,\text{GeV}^2$. As a result, the ratio $\Gamma(\pi^- \to e^-
\bar{\nu}_e)/\Gamma(\pi^- \to \mu^- \bar{\nu}_\mu)$ reaches values of about
$0.5$ at this magnetic-field strength.

In Ref.~\cite{GomezDumm:2025tlq}, the process $\pi^+ \to e^+
\nu_e$ was investigated in the presence of a background circularly
polarized electromagnetic plane wave. In this situation, four
independent form factors are required to describe the
one-pion-to-vacuum matrix elements. The electromagnetic plane wave
provides a theoretical description of a monochromatic laser field.
For laser frequencies $\omega$ of the order of eV, the leading
correction to the vacuum result is proportional to the vector form
factor and is shown to be suppressed by a factor of order
$(\omega/m_\pi)^{4/3}$. Therefore, no significant modifications of
the decay rate are expected in this case

In the present work, we investigate the decay of neutral pions into
electron-positron pairs in the presence of a uniform magnetic field.
The present experimental value for the branching ratio of the decay
$\pi^{0}\to e^{+}e^{-}$ in vacuum is BR$(\pi^{0}\to e^{+}e^{-})=(6.46\pm0.33)\times10^{-8}$
\cite{ParticleDataGroup:2026mpi}. This small value is due to the
fact that the process is dominated by a two-photon intermediate-state
contribution ($\pi^{0}\to\gamma\gamma\to e^{+}e^{-}$), and, consequently,
the corresponding branching ratio is suppressed by a factor $(\alpha/4\pi)^{2}\sim3.3\times10^{-7}$.
Now, in the presence of an external magnetic field, transitions between a neutral pion and a virtual
photon become possible. The mixing between photons and light bosons has been
studied extensively in the literature, particularly considering axions
and gravitons~\cite{Raffelt:1987im}, and also in the case of neutral
pions~\cite{Hattori:2013cra,Brauner:2017uiu}. In
Ref.~\cite{GomezDumm:2026rkn}, the $\pi^0$--$\gamma$ mixing induced by a
uniform magnetic field was analyzed within the NJL model. By diagonalizing
the corresponding mass matrix, the authors obtained the physical
neutral-pion eigenstate, denoted by $\tilde{\pi}^0$, which contains a
virtual-photon component. In the present work, we investigate how this
admixture enables a direct coupling of $\tilde{\pi}^0$ to an $e^+e^-$ pair,
giving rise to the decay $\tilde{\pi}^0 \to e^+e^-$ through an amplitude of
order ${\cal O}[\alpha/4\pi]$.

From the point of view of symmetries, the external magnetic field breaks
rotational invariance and thereby allows photon-pion mixing. Nevertheless,
the system remains invariant under rotations about the direction of the
magnetic field, so the projection of the total angular momentum along
this direction, $J_B \equiv \vec J\cdot\vec B/|\vec B|$, is conserved.
Taking the $\tilde{\pi}^0$ at rest, the spin projection along the
magnetic-field direction, $S_B \equiv \vec S\cdot\vec B/|\vec B|$, provides
a good quantum number for classifying particle states. The pion mixes, as it
should, only with the photon polarization whose spin projection along $\vec
B$ vanishes (see Refs.~\cite{Coppola:2023mmq,GomezDumm:2026rkn}). Thus, it
is seen that the decay $\tilde{\pi}^0 \to e^+e^-$ mediated by pion-photon
mixing is fully consistent with the conservation of $J_B$. Moreover, it is
found that both the electron and the positron may occupy the lowest Landau
level, implying that the energy threshold for this process is simply $2m_e$.
This conclusion differs from the one stated in Ref.~\cite{Brauner:2017uiu}.

The decay of neutral pions into electron-positron pairs in the
presence of an external electromagnetic field was previously
considered in Ref.~\cite{Hattori:2013cra}. The present study
differs from that work in two important respects. First,
Ref.~\cite{Hattori:2013cra} treated the $\pi^0$--$\gamma$ mixing
only to the leading order in the external magnetic field. The analysis
was based on the Wess--Zumino--Witten interaction, with one
electromagnetic field-strength tensor treated as a dynamical field
and the other as the external background. In contrast, using the
results of Ref.~\cite{GomezDumm:2026rkn}, here we incorporate the
$\pi^0$--$\gamma$ mixing to all orders in the magnetic field
within the NJL model.

Second, in Ref.~\cite{Hattori:2013cra} the decay rate was obtained from the
imaginary part of the vacuum polarization tensor at leading order in QED,
with the intermediate electron-positron pair described by vacuum fermion
states. In the present work, we explicitly account for the structure of the
outgoing leptons in the external magnetic field, dealing with the proper
lepton final states in the Landau gauge. We further discuss how the decay
rate for $\tilde{\pi}^0 \to e^+e^-$ can be recovered from the vacuum
polarization tensor when the intermediate leptons are described by charged
fermion propagators in the magnetic background.

The article is organized as follows. In Sec.~II we obtain the theoretical
expressions for the $\tilde\pi^0\to e^+e^-$ decay width in the framework of
a two-flavor NJL model. Then, in Sec.~III we show and discuss the
corresponding numerical results. Finally, in Sec.~IV we summarize our
conclusions.

\section{Theoretical framework}

\begin{figure}[hbt]
\centering
\includegraphics[width=0.3\textwidth]{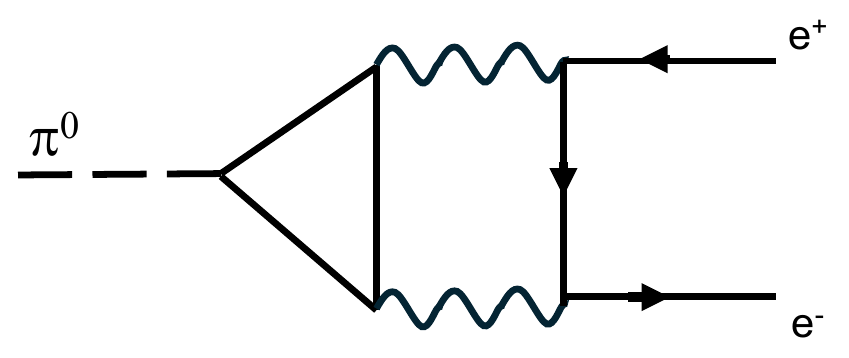}\ \
\includegraphics[width=0.35\textwidth]{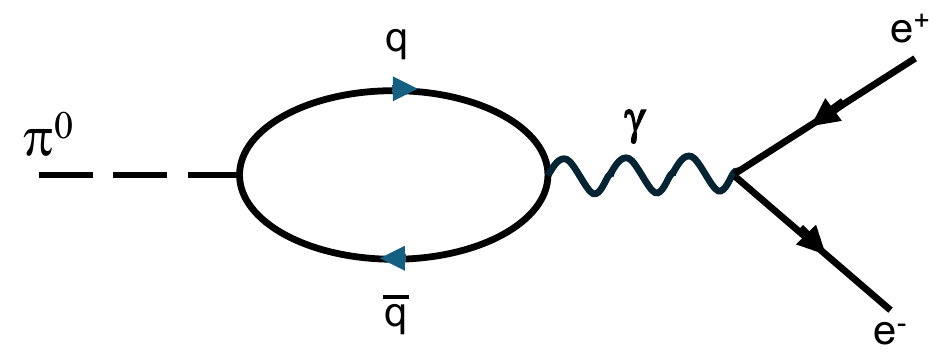}\ \
\includegraphics[width=0.17\textwidth]{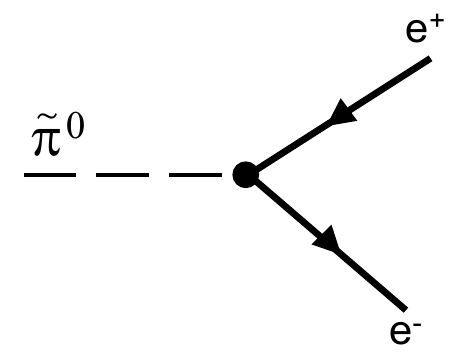} \\
\hspace{1.4cm}(a)\hspace{4.2cm}(b)\hspace{4.5cm}(c) \caption{(a) Feynman
diagram corresponding to $\pi^{0}\rightarrow e^{+}e^{-}$ decay in vacuum.
(b) Feynman diagram corresponding to $\pi^{0}\rightarrow e^{+}e^{-}$ decay
in the presence of an external uniform magnetic field, in a perturbative
calculation. Here leptons and quarks are described as charged particles in
the external magnetic field. (c) Feynman diagram corresponding to an exact
calculation of the decay process $\pi^{0}\rightarrow e^{+}e^{-}$ in the
presence of an external uniform magnetic field. Here, the
$\pi^{0}$--$\gamma$ mixing has been iterated to all orders in the effective
model ---together with diagrams corresponding to vacuum polarization---
leading to an effective coupling constant, $\mathcal{G}=e\,G_{\pi
qq}\,\tan\Theta$ (represented by the fat dot in the diagram). Leptons are
described as charged particles in the external magnetic field.}
\label{Fig0}
\end{figure}

The diagrams contributing to the decay $\tilde\pi^0\to e^+e^-$ are sketched
in Fig.~\ref{Fig0}. As stated above, in vacuum the decay $\pi^0\to e^+e^-$
is largely dominated by the contribution of a two-photon intermediate state,
i.e., the corresponding decay amplitude is ${\cal O}[(\alpha/4\pi)^2]$. At
the one-loop quark level, the relevant diagrams are of the form represented
in Fig.~\ref{Fig0}(a). In fact, the measured branching ratio, corresponding
to a partial decay width of about $5\times 10^{-13}$~GeV, is almost
saturated by the absorptive contribution given by the intermediate state in
which the two photons are on-shell~\cite{GomezDumm:1998gw}.

In the presence of an external magnetic field, $\pi^0$--one photon mixing is
enabled. Thus, the decay $\tilde\pi^0\to e^+e^-$ can be driven by one-loop
diagrams of the form represented in Fig~\ref{Fig0}(b), whose contribution to
the decay amplitude is of ${\cal O}[\alpha/4\pi]$. In this work, we
consider the case of a uniform magnetic field, treating hadronic
interactions in the framework of a two-flavor NJL model. For the description
of the $\pi^0$--$\gamma$ mixing within this model we rely on the analysis
recently performed in Ref.~\cite{GomezDumm:2026rkn}. As expected, after
diagonalization of the resulting $\pi^0$--$\gamma$ mixing matrix one obtains
an effective vertex $\tilde \pi^0e^+e^-$, as represented in
Fig.~\ref{Fig0}(c). The features and parameters of the NJL model, as well as the
expressions of the $\pi^0$ mass and wave function renormalization in the
presence of the magnetic field, can be found in
Ref.~\cite{GomezDumm:2026rkn}.

\subsection{$\pi^0$ coupling to leptons}

Let us consider an external uniform and static magnetic field $\vec B$
oriented along the $z$ (or 3) spatial axis, $\vec B = B\check z$. In the
presence of this field, the relevant polarization states of the photon
field $A^\mu$ involve polarization vectors $\epsilon^\mu(\lambda)$ given
by~\cite{Hattori:2012je}
\begin{equation}
\epsilon^\mu(1) = (0, p^2, -p^1,0)/\sqrt{-(p_\perp \cdot p_\perp)}\,\ , \qquad\qquad
\epsilon^\mu(2) = (p^3, 0, 0, p^0)/\sqrt{p_\parallel \cdot p_\parallel}\ ,
\label{polstates}
\end{equation}
where $p$ is the photon four-momentum, and we have defined ``parallel''
and ``perpendicular" vectors $p_\parallel^\mu = (p^0,0,0,p^3)$ and
$p_\perp^\mu = (0,p^1,p^2,0)$, respectively. As shown in
Ref.~\cite{GomezDumm:2026rkn}, from the analysis of the $\pi^0$--$\gamma$
mass matrix it is found that the $\lambda =1$ polarization state decouples,
while the $\lambda=2$ state mixes with the $\pi^0$ field. Thus, after
diagonalizing the mass matrix, the mass state associated with the neutral
pion is given by
\begin{equation}
\tilde\pi^0 \ = \ Z_\pi^{-1/2}\,\big( \cos\Theta\; \pi^0 -\, i\, \sin\Theta\;
a^{(2)}\big)\ ,
\label{deftheta}
\end{equation}
where $a^{(2)}$ is the electromagnetic field state corresponding to the
polarization vector $\epsilon(2)$. The values of the mixing angle $\Theta$
and the wave function renormalization constant $Z_\pi$, as well as the mass
of the $\tilde \pi^0$ state, have been calculated in
Ref.~\cite{GomezDumm:2026rkn} within the above mentioned two-flavor NJL
model as functions of the external magnetic field. In this way, the
$\tilde\pi^0$-lepton interaction Lagrangian (see Fig.~\ref{Fig0}(c))
is found to be given by
\begin{equation}
{\cal L}_{\rm int} \ = \ -ieG_{\pi qq}\,\tan\Theta\ \bar l\,
\gamma^\mu\, l\,\epsilon_\mu(2)\, \tilde \pi^0\ ,
\end{equation}
where $e$ is the electron charge, $l=e,\mu,\tau$ and $G_{\pi qq} \equiv
Z_\pi^{1/2}\cos\Theta$ (effective quark-pion coupling in the framework of
the NJL model). Since, as expected, $\tan\Theta$ is found to be of order
$e$, the interaction coupling is of order $\alpha$.

To simplify the notation, in what follows we remove the tilde in $\tilde
\pi^0$, denoting, as usual, the neutral pion mass state simply as $\pi^0$.

\subsection{$\pi^0\to e^+e^-$ decay amplitude}

The decay amplitude for the $\pi^0\to e^+e^-$ process has to be written
taking into account the form of the outgoing lepton states in the presence
of the external magnetic field. This requires to choose a specific gauge. We
follow here the prescription and the notation used in
Ref.~\cite{Coppola:2018ygv}, in which the states are given in the so-called
Landau gauge L2. The corresponding quantum numbers for a given charged
lepton state $|l(\breve q,\alpha)\rangle$ are the momentum components $q^2$,
$q^3$ and the Landau level $n$ (a nonnegative integer), together with the
polarization indices $\alpha =1,2$. In fact, although $q^2$ is needed to
specify the lepton quantum state, it depends on the gauge choice and does
not represent an observable physical quantity. The amplitude for the
decay of interest can be written as
\begin{equation}
{\cal M}(\pi^0(p)\to\;e^+(\breve k,\beta)\,e^-(\breve q,\alpha)) \ = \
e\,G_{\pi qq}\tan\Theta\int d^4 x\; e^{-ip\,x}\;\bar U^{-s}(x,\breve q,\alpha)\,\rlap/
\,\epsilon(2)\, V^s(x,\breve k,\beta)\ ,
\end{equation}
where $s={\rm sign}(B)$ and $p^\mu=(E_\pi,\vec p\,)$ is the pion momentum
four-vector, while $\breve q=(n,q^2,q^3),\alpha$ and $\breve
k=(m,k^2,k^3),\beta$ denote the electron and positron and quantum numbers,
respectively. We have also used the definitions
\begin{equation}
U^{-s}(x,\breve q,\alpha) = \sum_{\lambda=\pm} E^{-s}_{\breve
q,\lambda}(x)\Delta^\lambda\,u^{-s}(\breve q,\alpha)\ ,\qquad
V^{s}(x,\breve k,\beta) = \sum_{\lambda=\pm} E^s_{\breve k,-\lambda}(x)^\ast
\Delta^\lambda\,v^{s}(\breve k,\beta) \ ,
\end{equation}
where $\Delta^\pm = (1\pm i\gamma^1\gamma^2)/2$. Here, the function
$E^{-s}_{\breve q,\lambda}(x)$ is given by
\begin{equation}
E^{-s}_{\breve q,\lambda}(x) \ = \ \frac{(4\pi B_e)^{1/4}}{\sqrt{n_{-s\lambda}!}}\,
e^{-i(q^0 x^0 - q^2 x^2 - q^3 x^3)}\,
D_{n_{-s\lambda}}(\sqrt{2B_e}x^1 + s\sqrt{2/B_e}q^2)\ ,
\end{equation}
where $B_e=|eB|$, $n_{-s\pm}=n-(1\pm s)/2$ and $D_\ell(x)$ is the cylindrical parabolic
function
\begin{equation}
D_\ell(x) \ = \ 2^{-\ell/2}\,e^{-x^2/4}\,H_\ell(x/\sqrt{2})\ ,
\end{equation}
$H_\ell(x)$ being the Hermite polynomials, with the convention
$H_{-1}(x)=0$. The lepton energy corresponding to the quantum numbers $\breve q$
is given by
\begin{equation}
q^0 \ = \ \sqrt{m_l^2 + 2nB_e+(q^3)^2}\ .
\end{equation}
Explicit expressions for the spinors $u^{-s}(\breve q,\alpha)$ and $v^{s}(\breve
k,\beta)$ can be found in Ref.~\cite{Coppola:2018ygv}.

From the properties $\Delta^\lambda\gamma^{0,3}=\gamma^{0,3}\Delta^\lambda$
and $\Delta^\lambda \Delta^{-\lambda}=0$, it is seen that $\lambda$ has to
be equal for the $e^-$ and $e^+$ states. In addition, notice that for either
$n=0$ or $m=0$ if $s=+1(-1)$ only states with $\lambda =-(+)$ are allowed.
After integration over the spatial coordinates $x^0$, $x^2$ and $x^3$ one
finds
\begin{eqnarray}
{\cal M}(\pi^0(p)\to\;e^+(\breve k,\beta)\,e^-(\breve q,\alpha)) & \, = \, & \frac{e\, G_{\pi qq}\,\tan
\Theta}{2\sqrt{p_\parallel^2}}
\,(2\pi)^3\,\delta(E_\pi-q^0-k^0)\,\prod_{i=2,3}\delta(p^i-q^i-k^i)\,
\nonumber \\
& & \times\; \bar u^{-s}(\breve q,\alpha)\,\big(F_V \gamma^\mu \tilde
p_{\parallel,\mu} - F_A\gamma^\mu\gamma_5
p_{\parallel,\mu}\big)\,v^{s}(\breve k,\beta)\ ,
\label{M}
\end{eqnarray}
where $\tilde p_\parallel^\mu = (p^3,0,0,p^0)$, $F_V = F^s_{+} + F^s_{-}$ and $F_A =
F^s_{+} - F^s_{-}$, with
\begin{eqnarray}
F^s_\lambda & \, = \, & \frac{(4\pi B_e)^{1/2}}{\sqrt{n_{-s\lambda}!}\sqrt{m_{-s\lambda}!}}
\,\int dx^1\,e^{ip^1x^1}\,D_{n_{-s\lambda}}\big(\sqrt{2 B_e}x^1 + s\sqrt{2/B_e}q^2\big)
\nonumber \\
& & \times\;D_{m_{-s\lambda}}\big(\sqrt{2B_e}x^1 - s\sqrt{2/B_e}k^2\big)\ .
\end{eqnarray}
This integral can be performed analytically (see e.g.~App.~C of
Ref.~\cite{Coppola:2018ygv}). One has
\begin{equation}
F^s_\lambda(n,m,\vec p_\perp,q^2,k^2)
\ = \ e^{isp^1(q^2-k^2)/(2B_e)} \tilde F^s_\lambda(n,m,\vec p_\perp)\ ,
\end{equation}
where
\begin{eqnarray}
\tilde F^s_\lambda(n,m,\vec p_\perp) & = &
\,\frac{2\pi}{\sqrt{n_{-s\lambda}!}\sqrt{m_{-s\lambda}!}}\;
\,e^{-|\vec p_\perp|^2/(4B_e)} \nonumber\\
&& \times \begin{cases}
n_{-s\lambda}! \, \left(\dfrac{ip^1+s\, p^2}{\sqrt{2 B_e}}\right)^{m-n}
\!\! L_{n_{-s\lambda}}^{m-n}\left(\dfrac{|\vec p_\perp|^2}{2B_e}\right) \qquad
& \mathrm{if} \,\, m\geq n \ ,\\[4mm]
\, m_{-s\lambda}!
\, \left(\dfrac{-ip^1+s\, p^2}{\sqrt{2 B_e}}\right)^{n-m} \!\!
L_{m_{-s\lambda}}^{n-m}\left(\dfrac{|\vec p_\perp|^2}{2B_e}\right) &
\mathrm{if} \,\, n\geq m\ \ ,
\end{cases}
\label{Fs}
\end{eqnarray}
with $\vec p_\perp = (p^1,p^2)$. In fact, to obtain this last expression we
have introduced the replacement $k^2\to p^2-q^2$, taking into account the
delta function $\delta(p^2-q^2-k^2)$ in Eq.~(\ref{M}).

\subsection{$\pi^0\to e^+e^-$ decay width}

The treatment of the $\pi^0\to e^+e^-$ decay width requires some care, due
to the presence of the unphysical quantum numbers $q^2$ and $k^2$. It can be
conveniently written as
\begin{equation}
\Gamma_{e^+e^-} \ = \ \frac{1}{2E_\pi}\;\lim_{V,T\to\infty}\;\frac{1}{TV}
\;\lim_{p'\to p}\frac{1}{(2\pi)^2}\sum_{n,m=0}^\infty\int \frac{dq^2\,dq^3}{(2\pi)^22q^0}
\frac{dk^2\,dk^3}{(2\pi)^22k^0}\,\sum_{\alpha,\beta}\;{\cal M}_{i(p')\to f}^\ast
\;{\cal M}_{i(p)\to f}\ ,
\end{equation}
where ${\cal M}_{i(p)\to f}$ is a shorthand notation for the decay amplitude
analyzed in the previous subsection. The latter can be expressed as
\begin{equation}
{\cal M}_{i(p)\to f} \ = \ (2\pi)^3\,\delta(E_\pi-q^0-k^0)
\,\prod_{i=2,3}\delta(p^i-q^i-k^i)\, e^{isp^1(q^2-k^2)/(2B_e)}\;
\widetilde {\cal M}_{i(p)\to f}\ ,
\end{equation}
where
\begin{equation}
\widetilde {\cal M}_{i(p)\to f} \ = \ \bar u^{-s}(\breve q,\alpha)\,\big(J_V \gamma^\mu \tilde
p_{\parallel\mu} - J_A\gamma^\mu\gamma_5
p_{\parallel\mu}\big)\,v^{s}(\breve k,\beta)\ ,
\label{mtilde}
\end{equation}
with
\begin{equation}
J_{V} \ = \ \frac{e\, G_{\pi qq}\,\tan
\Theta}{2\sqrt{p_\parallel^2}} \,\big(\tilde F^s_+ + \tilde F^s_-\big)\ ,
\qquad\quad
J_{A} \ = \ \frac{e\, G_{\pi qq}\,\tan
\Theta}{2\sqrt{p_\parallel^2}} \,\big(\tilde F^s_+ - \tilde F^s_-\big)\ .
\end{equation}
One has in this way
\begin{eqnarray}
\Gamma_{e^+e^-} & \, = \, & \frac{1}{2E_\pi}\;\lim_{V,T\to\infty}\;\frac{1}{TV}
\;\lim_{p'\to p}\frac{1}{(2\pi)^2}\sum_{n,m=0}^\infty\int \frac{dq^3}{4\pi q^0}
\,\frac{dk^3}{4\pi k^0}\,\int \frac{dq^2}{2\pi}\frac{dk^2}{2\pi}
\, e^{is(p^1-p^{\,\prime 1})(q^2-k^2)/(2B_e)} \nonumber \\
& & \times \, (2\pi)^6\,\delta(E^{\,\prime}_\pi-q^0-k^0)
\,\delta(E_\pi-q^0-k^0)\,\prod_{i=2,3}\delta(p^{\,\prime\, i}-q^i-k^i)\,
\delta(p^i-q^i-k^i)\nonumber \\
& & \times \,\sum_{\alpha,\beta}\ \widetilde {\cal M}_{i(p')\to f}^\ast
\; \widetilde{\cal M}_{i(p)\to f}\ .
\end{eqnarray}

The integrals over the unphysical variables $q^2$ and $k^2$ can be carried
out taking into account the fact that these variables do not appear into the
reduced amplitudes $\widetilde{\cal M}$. One has
\begin{eqnarray}
\int \frac{dq^2}{2\pi}\frac{dk^2}{2\pi}
\, e^{is(p^1-p^{\,\prime 1})(q^2-k^2)/(2B_e)} \hspace{1.7cm} & & \nonumber \\
\times\; (2\pi)^2 \delta(p^{\,\prime\, 2}-q^2-k^2)\,
\delta(p^2-q^2-k^2)
& \, = \, & 2\pi B_e\ \delta(p^{\,\prime\, 1}-p^1)\,\delta(p^{\,\prime\, 2}-p^2)\ ,
\end{eqnarray}
which leads to
\begin{eqnarray}
\Gamma_{e^+e^-} & \, = \, & \frac{1}{2E_\pi}\;\lim_{V,T\to\infty}\;\frac{1}{TV}
\;\lim_{p'\to p}\;\frac{B_e}{2\pi}\,(2\pi)^4\,
\delta^{(4)}(p^{\,\prime}-p)\nonumber \\
& & \times\;\sum_{n,m=0}^\infty\int \frac{dq^3}{4\pi q^0}
\;\frac{dk^3}{4\pi k^0}\ \delta(E_\pi-q^0-k^0)\,\delta(p^{3}-q^3-k^3)
\;\sum_{\alpha,\beta}\; \widetilde {\cal M}_{i(p')\to f}^\ast\;\widetilde{\cal M}_{i(p)\to f}
\nonumber \\
& = & \frac{1}{2E_\pi}\;\frac{B_e}{2\pi}\;\sum_{n,m=0}^\infty\int \frac{dq^3}{4\pi q^0}
\;\frac{dk^3}{4\pi k^0}\ \delta(E_\pi-q^0-k^0)\,\delta(p^{3}-q^3-k^3)
\;\sum_{\alpha,\beta}\;\big|\widetilde {\cal M}_{i(p)\to f}\big|^2\ .
\end{eqnarray}
Here, we have made the usual identification
\begin{equation}
\lim_{p'\to p}\;(2\pi)^4\,\delta^{(4)}(p^{\,\prime}-p) \ = \
\lim_{p'\to p}\;\int d^4x\ e^{i(p^{\,\prime}-p)x} \ = \ TV\ .
\end{equation}

Now, taking into account the form of the reduced amplitude given in
Eq.~(\ref{mtilde}) and the properties of lepton spinors, we obtain
\begin{eqnarray}
\sum_{\alpha,\beta}\;\big|\widetilde {\cal M}_{i(p)\to f}\big|^2
& \, = \, &\ 4\,(|J_V|^2+|J_A|^2)\left[(p_\parallel\cdot q_\parallel)\,(p_\parallel\cdot k_\parallel)\,
+ \, (\tilde p_\parallel\cdot q_\parallel)\,
(\tilde p_\parallel\cdot k_\parallel)\,+m_e^2\,p_\parallel^2\right]\nonumber \\
& &\; +\  8\, B_e\,\sqrt{n \, m}\,(|J_V|^2-|J_A|^2)\,p_\parallel^2\ .
\end{eqnarray}

As expected, many of the above expressions become simplified if we consider
the rest frame of the decaying pion, $p^\mu =(m_{\pi^0},0,0,0)$. In this
case, as seen from Eq.~(\ref{Fs}), only final states with $n=m$ are allowed.
Recalling that for $s=+1(-1)$ one has only outgoing states with
$\lambda=-(+)$, one has
\begin{equation}
J_{V} = \frac{\pi e\, G_{\pi qq}\,\tan
\Theta}{m_{\pi^0}} \;(2-\delta_{n0})\,\delta_{mn}\ ,
\qquad\qquad
J_{A} = -\,\frac{s\,\pi e\, G_{\pi qq}\,\tan
\Theta}{m_{\pi^0}} \;\delta_{n0}\,\delta_{mn}\ ,
\end{equation}
and
\begin{equation}
\sum_{\alpha,\beta}\;\big|\widetilde {\cal M}_{i(p)\to f}\big|^2
\ = \ (4\pi eG_{\pi qq}\tan\Theta)^2\,
\big[\,4nB_e+(2-\delta_{n0})\,m_e^2\,\big]\,\delta_{mn}\ .
\end{equation}
Then, the final expression for the $\pi^0\to e^+ e^-$ decay width is given by
\begin{equation}
\Gamma_{e^+e^-}(B_e) \ = \ \frac{4\,\alpha B_e}{m_{\pi^0}^2}\,\big(G_{\pi qq}\tan\Theta\big)^2
\,\sum_{n=0}^{n_{\rm max}}\;\frac{ 4nB_e+(2-\delta_{n0})\,m_e^2
}{\sqrt{m_{\pi^0}^2-8nB_e-4m_e^2}}\ ,
\end{equation}
where
\begin{equation}
n_{\rm max} \ = \ {\rm floor}\Big(\,\frac{m_{\pi^0}^2-4m_e^2}{8B_e}\,\Big)\ .
\label{nmax}
\end{equation}
This result is found to be consistent with the analytical expressions
of fermion loops contributing to the photon self-energy obtained in
Ref.~\cite{GomezDumm:2026rkn} for the calculation of the $\pi^0$--$\gamma$
mixing matrix. Through this mixing, the absorptive part of electron loops can
be directly related with the $\pi^0\to e^+ e^-$ decay width.

It is worth to point out that the final $e^+e^-$ state can be such
that both particles lie in the lowest Landau level (i.e., $n=m=0$), the
resulting decay width being in that case proportional to $m_e^2$. In fact,
it can be seen that in the limit $m_e\to 0$ lepton LLL states turn out to be
chirality and helicity eigenstates (see e.g.~Ref.~\cite{Coppola:2019idh}).
Taking into account that in the $\pi^0$ rest frame momentum conservation
would require both states to have the same chirality, it is seen that the
one-photon contribution to the decay has to vanish for $m_e\to 0$. In
addition, it is worth mentioning that the $\pi^0$ mass is not constant but
shows some dependence on the magnetic field, due to both the
$\pi^0$--$\gamma$ mixing and the effect of the external field on the $\pi^0$
constituent quarks~\cite{GomezDumm:2026rkn}.

\section{Numerical results}

As stated, we consider the $\pi^0\to e^+e^-$ process in the presence of the
magnetic field $\vec B$ within the framework of a two-flavor NJL model. The
main features of the model, as well as the values of the corresponding
parameters, can be found in Ref.~\cite{GomezDumm:2026rkn}. We also refer to
that work for the analysis of the $\pi^0$--$\gamma$ mixing angle and the
calculation of the $\pi^0$ mass and wave function renormalization under the
external magnetic field.

\begin{figure}[htb]
   \centering{}\includegraphics[width=0.95\textwidth]{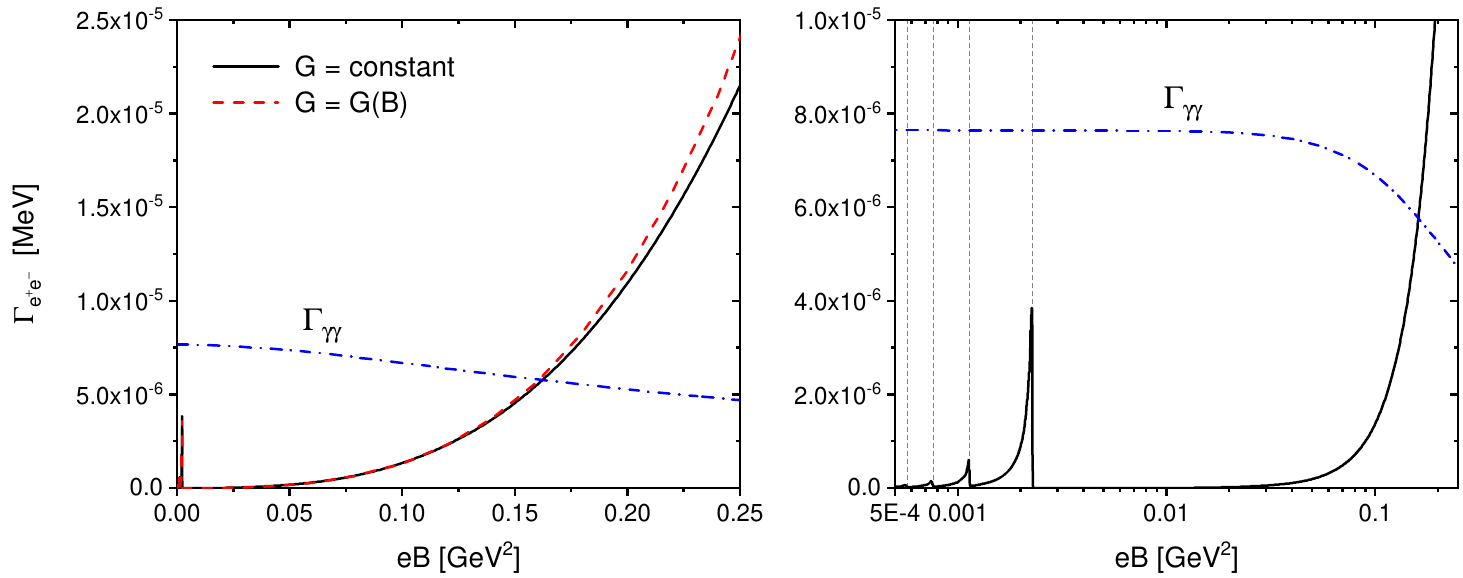}
\caption{$\pi^0\to e^+e^-$ decay width as a function of $eB$, the latter
given in linear (left) and logarithmic (right) scales. Solid and dashed
lines correspond to models with constant and $B$-dependent strong coupling
$G$, respectively. Results for the $\pi^0\to\gamma\gamma$ decay width
(dash-dotted lines) are included for comparison.}
\label{Fig1}
\end{figure}

Our numerical results for the $\pi^0\to e^+e^-$ decay width
$\Gamma_{e^+e^-}$ as a function of $eB$ are shown in Fig.~\ref{Fig1}. In the
left panel we show these results for values of $eB$ up to 0.25~GeV$^2$
(i.e., up to $\sim 14\,m_\pi(0)^2$). Solid and dashed lines correspond
respectively to NJL models in which the strong four-quark coupling $G$ is
constant and in which it changes with the magnetic field in such a way that the
model is able to reproduce the so-called ``inverse magnetic catalysis
effect'' (see Ref.~\cite{GomezDumm:2026rkn} for details and references). For
comparison, we include in the graph the values obtained within the same
model for the anomalous decay of the $\pi^0$ into two
photons~\cite{Coppola:2025nus}, which largely dominates the $\pi^0$ decay
width in vacuum. Notice that the probability of both processes becomes
comparable for $eB\sim 0.15$~GeV$^2$, while for larger values of the
magnetic field the decay to $e^+e^-$ turns out to be the dominant one.

In the right panel of Fig.~\ref{Fig1} we display basically the same results,
now taking a logarithmic scale for the horizontal axis. This is done in
order to show the values for the decay width corresponding to lepton states
beyond the lowest Landau level, which can be hardly observed in the plot on
the left hand side. According to the upper limit of the sum in
Eq.~(\ref{nmax}), for large values of $eB$ only states with $n=m=0$
contribute. States with $n=m=1$ become allowed for $eB$ lower than
$(m_{\pi^0}^2-4m_e^2)/8 \simeq 2.28\times 10^{-3}$~GeV$^2$. Now, at this
value of $eB$ a jump of several orders of magnitude in the value of the
decay width occurs. The reason is that, as commented in the final part of
the previous section, the decay to LLL lepton states is suppressed by the
electron mass, while this is not the case for $n=m=1$ states. As a
consequence, for relatively low values of $eB$ of about 0.002~GeV$^2$ (i.e.,
$\sim m_{\pi^0}^2/10$), it is seen that $\pi^0$ decays into $e^+e^-$
represent a significant fraction (of the order of 10\%) of the total width.
We recall that the $\pi^0\to e^+e^-$ branching ratio for $B=0$ is of the
order of $10^{-8}$.

\begin{figure}[htb]
    \centering{}\includegraphics[width=0.59\textwidth]{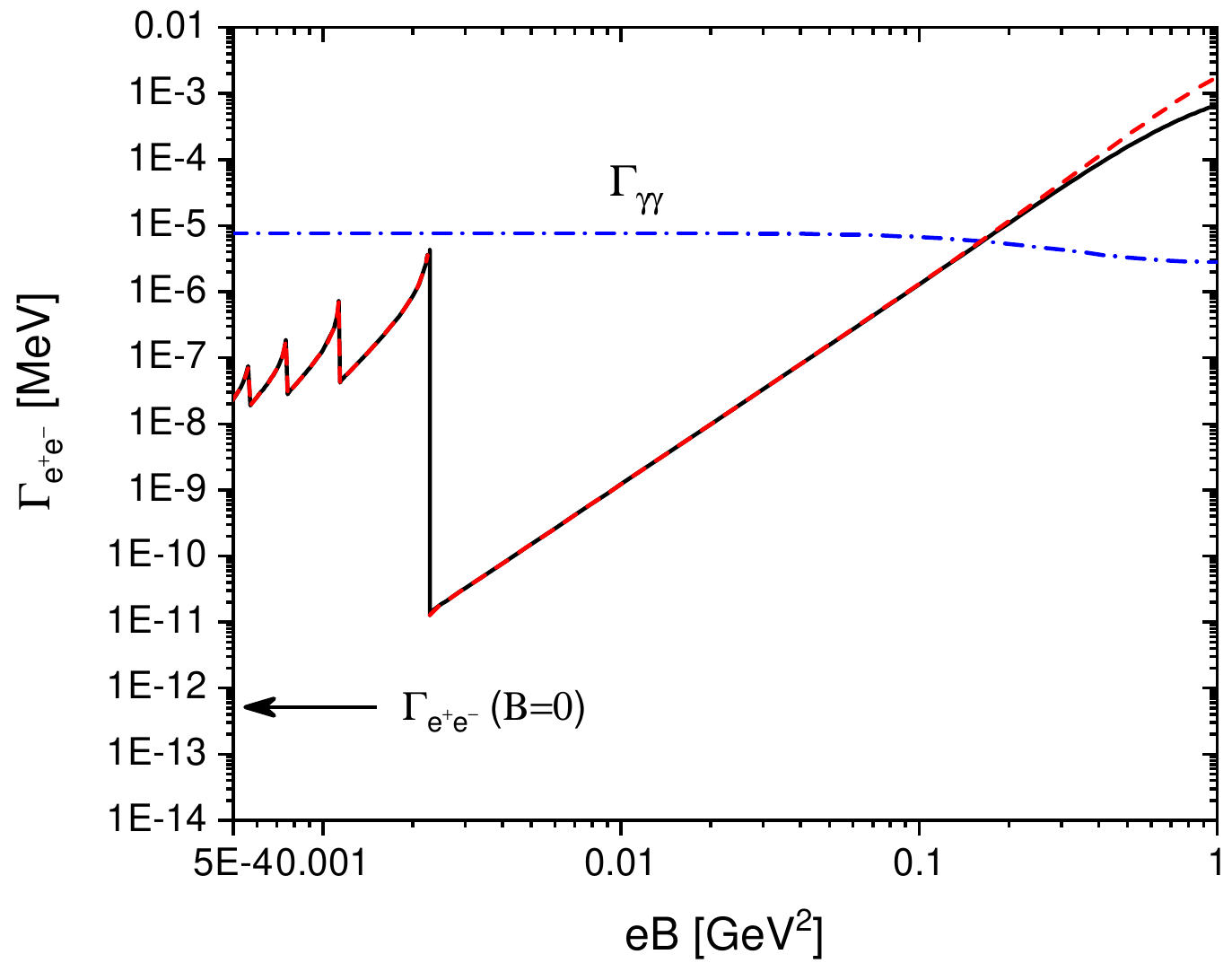}
\caption{$\pi^0\to e^+e^-$ decay width as a function of $eB$, using
logarithmic scales. Solid and dashed lines correspond to models with
constant and $B$-dependent strong coupling $G$, respectively. Results for
the $\pi^0\to\gamma\gamma$ decay width (dash-dotted line) are included for
comparison. The arrow indicates the value of the $\pi^0\to e^+e^-$ width for
no external field.}
\label{Fig2}
\end{figure}

To have a clearer picture of the results discussed above, in
Fig.~\ref{Fig2} we plot the width $\Gamma_{e^+e^-}$ as a function of $eB$
taking logarithmic scales both on the horizontal and vertical axes and
extending the range of values of $eB$ up to 1~GeV$^2$. It can be seen that
at $eB \simeq 2.28\times 10^{-3}$~GeV$^2$ there is a jump of five orders of
magnitude, arising from a relative factor $m_e^2/m_{\pi^0}^2$. The
subsequent peaks for the occurrence of $n=2,3,4$ thresholds can also be
observed. It is also seen that, up to large values of $eB$, the logarithm of
$\Gamma_{e^+e^-}$ grows linearly with $\log B$. This can be very well fitted
with a behavior $\Gamma_{e^+e^-} \propto (eB)^3$, which is consistent with a
perturbative calculation of the $\pi^0\to e^+e^-$ process obtained from a
single quark loop. Due to this behavior, relatively large values of
$\Gamma_{e^+e^-}$ can be obtained for large magnetic fields (where only
$n=m=0$ final states are allowed) in spite of the $m_e^2$ suppression. In
particular, for $eB=1$~GeV$^2$ we obtain $\Gamma_{e^+e^-}\simeq 0.7\times
10^{-3}$~MeV and $1.8\times 10^{-3}$~MeV for the models with constant and
$B$-dependent coupling $G$, respectively. The obtained behavior
differs from the one stated in Ref.~\cite{Hattori:2013cra}, where a
quadratic growth with $eB$ is found. We recall that in that reference the
external magnetic field is treated perturbatively, and lepton fields are
treated considering fermion states in vacuum. In Fig.~\ref{Fig2} we also
include, for comparison, the values obtained within the two-flavor NJL model
for the $\pi^0\to\gamma\gamma$ decay width (blue dashed-dotted line). In
addition, we indicate with an arrow the measured value of
$\Gamma_{e^+e^-}$ in vacuum, given by about $5\times 10^{-13}$~GeV.

It is also worth mentioning that we find a large effect of the
external field on the width $\Gamma_{e^+e^-}$, although the
$\pi^0$--$\gamma$ mixing remains relatively suppressed. The relative
amplitude of the photon component in the $\tilde{\pi}^{0}$ state is
determined by the mixing angle $\Theta$ in Eq.~(\ref{deftheta}). From
Ref.~\cite{GomezDumm:2026rkn}, the values of $\tan\Theta$ vary from zero for
$eB=0$ to $\tan\Theta\simeq 0.1$ for $eB=1$~GeV$^2$ in the case of a
constant NJL coupling $G$, while in the case of a $B$-dependent coupling
$G(B)$, for $eB=1$~GeV$^2$ one has $\tan\Theta\simeq 0.3$. In both cases,
$\tan\Theta$ grows monotonically. The coupling constant $G_{\pi qq}$, on the
other hand, can be modified by about 20\% to 50\% for the studied range of
$eB$, and it is more sensitive to the change of a constant $G$ to a
$B$-dependent coupling $G(B)$ (details can be found in
Ref.~\cite{GomezDumm:2026rkn}).

\section{Conclusions}

We study here the $\pi^0\to e^+e^-$ decay in the presence of an
external uniform magnetic field $\vec B$. It is seen that the interaction of
$\pi^0$ constituent quarks with the external field enables $\pi^0$--$\gamma$
mixing, implying the existence of one-photon exchange contributions to the
$\pi^0\to e^+e^-$ amplitude that become important for large values of $B$.
Notice that for $B=0$ the decay can proceed only via two-photon exchange,
the corresponding branching ratio being lower than $10^{-7}$.

To perform actual calculations of the decay width, we describe low energy
pion-quark interactions considering a two-flavor NJL model. The analysis of
$\pi^0$--$\gamma$ mixing within this framework has been previously carried
out in Ref.~\cite{GomezDumm:2026rkn}. For values of the magnetic
field starting at $eB\simeq 2.28\times 10^{-3}$~GeV$^2$, we show that both
outgoing leptons lie in their lowest Landau levels. After a proper treatment of
initial and final states in the presence of the external field, we obtain an
analytical expression for the decay width $\Gamma_{e^+e^-}$ in terms of the
$\pi^0$--$\gamma$ mixing angle and the $\pi^0$-quark effective coupling.
From a numerical analysis (supported by perturbative calculations) it is
seen that $\Gamma_{e^+e^-}$ grows with $eB$ approximately as $(eB)^3$ for a
wide range of values of $eB$. As a consequence, despite the existence of
a suppression factor $(m_e/m_{\pi^0})^2$, for $eB\sim 0.15$~GeV$^2$ it is
found that $\Gamma_{e^+e^-}$ becomes comparable to the
$\pi^0\to\gamma\gamma$ decay width $\Gamma_{\gamma\gamma}$ (which remains
approximately flat when varying $eB$~\cite{Coppola:2025nus}). Moreover, for
larger values of $eB$ the decay channel $\pi^0\to e^+e^-$ turns out to be
the dominant one. This general result is found to be valid for a NJL model
in which the effective quark coupling $G$ is taken as a constant, and also
in the case in which $G$ has some dependence with the magnetic field.

Our results also show that the decay $\pi^0\to e^+e^-$ can be relatively
significant even for values of $eB$ lower than $m_{\pi^0}^2$. From our
numerical calculations, we find that when $eB$ is reduced up to the LLL
threshold $\simeq 2.28\times 10^{-3}$~GeV$^2$, $\Gamma_{e^+e^-}$ gets
reduced up to about $10^{-11}$~MeV, a very low value compared to
$\Gamma_{\gamma\gamma}\sim 8\times 10^{-6}$~MeV. However, this situation
changes if $eB$ lies right below this threshold, where the decay into $n=1$
lepton Landau levels is allowed. For these states, the suppression factor
$(m_e/m_{\pi^0})^2$ is not present, which leads to a jump in
$\Gamma_{e^+e^-}$ of five orders of magnitude. Thus, for values of $eB$
reaching the LLL threshold from below, the $\pi^0\to e^+e^-$ decay width is
expected to be comparable in order of magnitude to the
$\pi^0\to\gamma\gamma$ decay width.

\section*{Acknowledgments}

This work has been partially funded by National University of La Plata
(Argentina) under Project No.~X960 and by Ministerio de Ciencia,
Innovaci\'on y Universidades (Spain), PID2024-158190NB-C21.

\end{document}